\documentclass[runningheads]{llncs}

\usepackage[T1]{fontenc}
\usepackage{newtxtext}
\usepackage[varvw]{newtxmath}
\usepackage{graphicx}
\usepackage{array}
\usepackage{booktabs}
\usepackage{url}
\usepackage{color}

\usepackage[hidelinks]{hyperref}

\graphicspath{{figs/}}

\begin{document}

\title{LLMCon: External Game Augmentation That Reshapes How Games Are Played at the Controller Layer}
\titlerunning{LLMCon}

\author{Kazutaka Kurihara\inst{1}\orcidID{0000-0003-3980-9774} \and Ayaka Maruyama\inst{1,2}}
\authorrunning{K. Kurihara and A. Maruyama}
\institute{Tsuda University, 2-1-1 Tsuda-machi, Kodaira, Tokyo 187-8577, Japan\\
\email{kurihara@tsuda.ac.jp}
\and
Japan Society for the Promotion of Science, Tokyo, Japan}

\maketitle

\begin{abstract}
Changing how a game is played makes it possible for diverse players to enjoy a game together and for each player to play with a control environment and a difficulty level suited to that player.
However, changes that go beyond the range of the settings provided by a game require obtaining and modifying its source code.
We therefore propose \emph{external game augmentation at the controller layer}, which changes how a game is played by intervening in the controller layer, a layer that lies between the player and the game and is de facto standardized, and we implemented LLMCon, a virtual game controller.
LLMCon is recognized by the game as a standard input device and is equipped with an MCP server that handles runtime modification of human input, connections across controllers, and the design of the controller's form, so that an external LLM can change how the game is played.
By separating the judgments made by the LLM from the fast and precise frame-level input processing, it operates with an added latency of about 1.5 milliseconds.
As application cases, we implemented difficulty adjustment, skill-gap adjustment, the connection of different games, improved accessibility, and gamification, and showed that changes to how games are played that have different purposes can be realized with a common mechanism.

\end{abstract}

\section{Introduction}
\label{sec:intro}

When playing a competitive game against an opponent of different ability, the stronger side sometimes voluntarily sets a handicap that prohibits the input and execution of particular moves.
When players enjoy a game they have mastered, it is also common to see \emph{shibari} play (self-imposed challenge play), in which players deliberately impose constraints on themselves, such as holding the controller upside down.
Players with limited finger movement sometimes play using a one-handed controller or a configuration in which the button assignments have been changed.
These are each talked about as separate practices, but none of them modifies the game itself at all; they change only the part concerning the player's input.
In this paper, we call the span through which the player's input travels until it reaches the game the \emph{controller layer}, and we take the position that how a game is played is determined not only by the game itself but also at the controller layer.

Digital games are a vast cultural asset, but rewriting their internals to change how they are played requires obtaining the source code by appropriate means, as well as knowledge and implementation that depend on the internal structure of each game.
At the controller layer, one can intervene without modifying the game itself at all; the player's operations pass through the controller, a common entry point regardless of the kind of game; and the format of that input is de facto standardized on each platform. In principle, therefore, such an intervention acts on many controller-compatible games.
We call this position \emph{external game augmentation at the controller layer}.

Individual interventions such as delaying input, disabling some buttons, and replacing assignments have been realized as separate mechanisms for each purpose, such as difficulty adjustment, ensuring accessibility, and shared control.
The very idea of intervening in the controller layer has also been proposed earlier, as middleware for programming input to games~\cite{GameControllerizer}.
In all of these, a person must design in advance how to intervene and prepare it as settings or a dedicated program, and the way of intervening cannot be changed in the middle of play.

What we propose is not an individual intervention technique; it is to carve out what the controller layer can do as a \emph{vocabulary} of \emph{rules that change how a game is played}, and to make it possible to compose them in combination from the outside.
This vocabulary consists of six groups: obtaining state, injecting input, modifying input, designing the form of the controller, connecting across controllers, and referring to the log (Sect.~\ref{sec:mcp}).
Each piece of prior work has realized one of these groups.
We bring the six together as one vocabulary and expose them as tools of MCP (Model Context Protocol)~\cite{MCP}.

In this research, a large language model (LLM) takes the role of conceiving and composing the rules of how to play, and proceeds on the basis of dialogue with the user.
Rather than only preparing rules in advance, the way of playing can be selected, created, and changed in the middle of play as well, according to the situation and the requests.
The target applications are difficulty adjustment for single-player games, skill-gap adjustment for player-versus-player games, connection at the controller layer between games of different structure~\cite{Karuta}, improved accessibility, and gamification as typified by Toolification of Games~\cite{Toolification-JP}, which achieves non-game purposes within the redundant spaces of existing games.

The implementation of this vocabulary is \emph{LLMCon}, an external virtual game controller that can be operated from an LLM through MCP.
The most distinctive feature of this research is the division of roles.
The fast and precise frame-level input processing is handled by the fast execution unit, and the LLM handles only semantic judgments at low frequency (Sect.~\ref{sec:separation}).

The contributions of this research are the presentation of this vocabulary and division of roles; the implementation of the standalone tool LLMCon and the measurement showing that the newly added latency stays at about 1.5 milliseconds; and the demonstration, as cases we produced in Sect.~\ref{sec:cases}, that six changes to how games are played that at first glance have separate purposes can be composed with the same vocabulary.
LLMCon itself and the LLM skill for it are released as open source\footnote{\url{https://github.com/qurihara/LLMCon}}.

\section{Related Work}
\label{sec:related}

In this research, we call attempts to change the properties of a game from the outside, without modifying the game itself, \emph{external game augmentation}.
External augmentation includes approaches that intervene on the display or sound side to control advantage and disadvantage~\cite{NakamuraColor2,NakamuraColor} and approaches that intervene on the side of the game's progress via an emulator~\cite{Symbiosis}; this research intervenes in the controller layer.
The authors have proposed Picognizer~\cite{Picognizer}, which recognizes internal state from the electronic sounds of games, and GameControllerizer~\cite{GameControllerizer}, which makes input programmable.
This research enables an externally connected LLM to perform the rule description of the latter through MCP.

One application of external game augmentation is the connection of different games; an environment in which one can compete with others using one's favorite game or the game one is good at is expected to have the benefit of increasing opportunities for communication.
One general-purpose approach goes through abstract numerical values such as scores and evaluation values, as in Game-2-X~\cite{Game2X}; while it can connect a wide range of games, the effect that an action in one game has on the other party's game is hard to grasp intuitively, and it is hard for the players to feel that they are having a shared experience.
Hyakunin Isshu Karuta vs.\ Whac-A-Mole~\cite{Karuta}, which realized the feeling of a shared experience on the basis of the similarity between games, required discovering similar games and designing the connection method by hand.
The connection in this research is positioned between these: because it takes as its point of contact the controller input common to almost all games, generality can be maintained, and because what is connected is reflected as concrete operations, we expect that the ``feeling of a shared experience'' is easy to realize.

Research that adjusts difficulty and skill gaps by intervening in the input layer includes Bateman et al.~\cite{Bateman}, who presented hard-to-perceive balancing of competitive play, and subsequent studies~\cite{Gerling,VicencioMoreira}; hard-to-perceive dynamic difficulty adjustment in Japan~\cite{MikamiDDA}; hard-to-notice operation assistance~\cite{YuiFukuchi}; and the authors' mutually imperceptible skill adjustment~\cite{MaruyamaICEC}.
There are also PartyAssist~\cite{PartyAssist}, which injects assistance into unmodified commercial games through screen recognition; GamePals~\cite{GamePals}, a shared-control system that merges inputs and outputs them to a virtual controller; SUKI+~\cite{SUKI}, which converts body movements into alternative input; and EnableController~\cite{EnableController}, in which generative AI composes the mapping of inputs from natural language.
This research makes it possible to compose the efforts that these have realized individually using a common vocabulary of the controller layer and rule description by an LLM.

Prior work that connects LLMs or MCP to games falls into two categories.
The first is work in which an LLM plays the game in place of a human player, such as controller\_mcp~\cite{controller_mcp} and Orak~\cite{Orak}; these are built on ViGEm~\cite{ViGEm} and vgamepad~\cite{vgamepad}, which create virtual controllers, but they do not support the modification of human input or the coordination of multiple controllers.
The second is work that does not target play at runtime, such as MCP integrated into editors and research that uses LLMs as testers of difficulty~\cite{LLMTester}.
The closest to this research is an MCP server that drives a controller adapter as a synthetic player~\cite{JoypadMCP}, but it is a configuration in which the LLM operates the game and has no mechanism for modifying human input.
In this research, the LLM does not play the game; it changes the conditions under which humans play.

This research differs from prior work in three respects: the LLM can modify human controller input at runtime, multiple controllers and games can be connected, and the form of the controller itself can be designed dynamically. We bring these together as one vocabulary and provide them as a mechanism that can be operated from an LLM.
Among prior work, that in which an LLM plays the game does not compete with this research; if its output is connected to an input adapter, it can be integrated as an input source.

\section{Design: Composing How a Game Is Played at the Controller Layer}
\label{sec:design}

In this section, we describe the position of treating the controller layer not as a layer that merely conveys input to the game but as a layer that composes the way of playing itself.

\subsection{Rules That Change How a Game Is Played}
\label{sec:rules}

The rules placed in the controller layer are divided into three kinds: changing input, connecting inputs, and reshaping the input interface.
The first kind is rules that change the input itself.
There are thirteen transformations in total: five for digital buttons (disabling, remapping, rapid fire, inversion, and response-delay setting) and eight for analog input (sensitivity setting, dead-zone setting, inversion, limiting the maximum value, response-curve setting, axis swapping, rotation, and setting an upper limit on the rate of change).
Each of them is described as data that holds the type of operation, its target, its amount, and its time window, so changes over time such as ``the first 30 seconds are as usual, and after that the response gradually becomes slower'' can also be described statically.

The second kind is rules that connect inputs with each other.
With an event that occurred on one controller as a trigger, a modification or an injection of input is applied to another controller.
The triggering events are those detected on human input: the press edge of a button, its release edge, and a command in which buttons are pressed in a prescribed order.
Because a command is detected by specifying in milliseconds the maximum interval between inputs, commands such as the Hadoken of fighting games can be used as triggers.
There are two kinds of actions to apply: modification of input, in which a rule of the first kind is overlaid for a specified number of seconds as a layer separate from the other party's standard mapping and is automatically removed when it expires; and injection of input, in which the other party is made to press a button or to execute a predefined macro.
The route does not use a central hub; actions are sent directly to each LLMCon, and one can also specify oneself as the other party.

The third kind is rules that reshape the very interface that receives input.
LLMCon serves a virtual controller page in the browser and merges the operations performed there into the same route as a physical controller, so the rules of the first kind are applied equally.
The appearance of this page is described as HTML and can be replaced; for example, if the size and placement of the buttons are changed, the difficulty of operation changes directly in accordance with Fitts's law.

\subsection{Separating the Decision of Rules from Their Fast Execution}
\label{sec:separation}

We clearly separate who decides the rules from how the rules are executed.
In a configuration in which the LLM examines and transforms each individual button input every time, LLM inference takes several seconds and frame-accurate operation breaks down.
The same has been reported for a prior implementation: because a round trip takes 3 to 6 seconds per judgment, what can be played is said to be limited to turn-based games and menu operations~\cite{JoypadMCP}.

The processing involved in executing rules includes processing that does not require the LLM's judgment, such as ``delay the input by 100 milliseconds,'' and judgments that cannot be written down as rules of the controller layer, such as ``the score is rising too fast.''
Therefore, the decision of rules is handled by the LLM at low frequency, and the detection of events and the execution of actions within the rules are handled by code that runs quickly and precisely on a per-frame basis (hereafter, the \emph{fast execution unit}).

\section{Implementation: LLMCon}
\label{sec:impl}

LLMCon is software that is recognized by the game as a standard input device, and it integrates the fast execution unit of the virtual controller and the MCP server into a single process.

\subsection{Overall Architecture}
\label{sec:arch}

\begin{figure}[tb]
\centering
\includegraphics[width=0.62\textwidth]{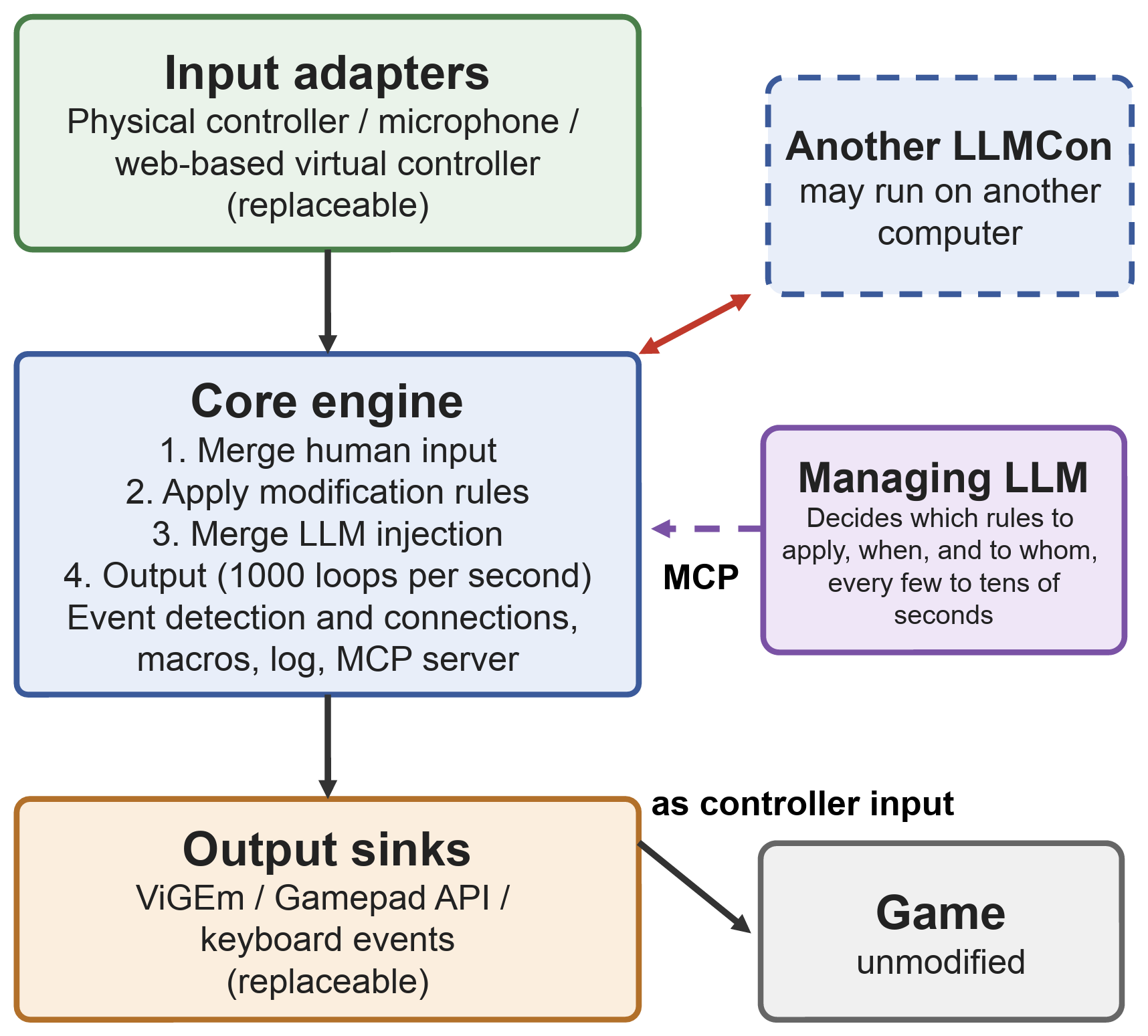}
\caption{Overall architecture of LLMCon and the flow of information.}
\label{fig:arch}
\end{figure}

LLMCon consists of three parts: input adapters that receive human operations; a core engine that merges and modifies the received operations and handles connections, logging, and the MCP server (corresponding to the fast execution unit of Sect.~\ref{sec:separation}); and output sinks that output the state finalized by the engine to the outside. Both ends are replaceable (Fig.~\ref{fig:arch}).
The main loop of the engine runs 1000 times per second; it applies the modification rules to the human input obtained by merging physical input and software input, and after that merges in the input injected by the LLM and outputs the result.

There are input adapters for physical controllers, the web-based virtual controller, and microphone input, and the input from any of them is merged as human input, so the modification rules are applied equally.

There are three kinds of output sinks.
For output to a virtual controller, we use ViGEm~\cite{ViGEm}, and the game recognizes it as an ordinary Xbox 360 controller.
For browser games, we prepared a route in which a script injected before the page loads receives the finalized state from LLMCon and replaces \texttt{navigator.getGamepads} to return it in the form of the standard mapping of the Gamepad API, and a route that converts it into keyboard events.
Because both go through standard functions and events provided by the browser, existing browser games can be operated from the outside just as they were created, without referring to or modifying the game's code.

Connections across controllers are completed on the loop of the fast execution unit, and the actions sent and received are recorded for observation only, so the managing LLM can refer to this log and make adjustments through low-frequency judgments.
The core engine is implemented in .NET, and we confirmed that it runs on Windows and Mac.

\subsection{Composing Rules Through MCP}
\label{sec:mcp}

All of the functions described so far are exposed to the LLM as MCP tools, and the 31 tools are divided into six groups (Table~\ref{tab:tools}): obtaining state (\texttt{get\_state} and others), injecting input (\texttt{tap}, \texttt{run\_macro}, and others), modifying input (\texttt{set\_mapping} and others), designing the form of the controller (\texttt{set\_controller\_ui} and others), connecting across controllers (\texttt{add\_connection} and others), and referring to the log (\texttt{get\_events}).
Each tool comes with a description written on the premise that an LLM will refer to it, and the tools can be operated as they are from existing MCP clients.
Each piece of prior work has realized one of these groups.

\begin{table}[tb]
\caption{The MCP tools (31 in total) and an overview of their functions.}
\label{tab:tools}
\centering
\footnotesize
\setlength{\tabcolsep}{4pt}
\begin{tabular}{>{\raggedright\arraybackslash}p{0.21\textwidth}>{\raggedright\arraybackslash}p{0.73\textwidth}}
\toprule
Group & Tool names (overview of functions) \\
\midrule
Obtaining state and configuring input devices (10) & \texttt{get\_info} (name, port, and connection status), \texttt{get\_state} (the finalized output state), \texttt{list\_pads} / \texttt{select\_pad} (listing and selecting physical controllers), \texttt{get\_pad\_raw} (raw values of a physical controller), \texttt{get\_pad\_profile} / \texttt{set\_pad\_axes} / \texttt{set\_pad\_buttons} (assignment of axes and buttons), \texttt{set\_pad\_hidden} (making it invisible to other processes), \texttt{set\_mic\_trigger} (a button that is pressed while the user is vocalizing) \\
\addlinespace
Injecting input (11) & \texttt{tap} / \texttt{hold} / \texttt{release} / \texttt{release\_all} (pressing and releasing buttons), \texttt{set\_stick} / \texttt{set\_trigger} (values of the sticks and analog triggers), \texttt{set\_fps} (the reference for frame counts), \texttt{define\_macro} / \texttt{run\_macro} / \texttt{stop\_macro} / \texttt{list\_macros} (frame-accurate macros) \\
\addlinespace
Modifying input (1) & \texttt{set\_mapping} (the set of modification rules applied to human input) \\
\addlinespace
Designing the form of the controller (5) & \texttt{set\_controller\_ui} / \texttt{get\_controller\_ui} / \texttt{reset\_controller\_ui} (replacing, obtaining, and resetting the HTML of the interface), \texttt{list\_controller\_presets} / \texttt{set\_controller\_preset} (listing and applying built-in designs) \\
\addlinespace
Connecting across controllers (3) & \texttt{add\_connection} / \texttt{remove\_connection} / \texttt{list\_connections} (adding, removing, and listing connections that act on the other party with an event as a trigger) \\
\addlinespace
Referring to the log (1) & \texttt{get\_events} (the observation-only event log) \\
\bottomrule
\end{tabular}
\end{table}

\subsection{Performance Evaluation}
\label{sec:perf}

Because it is a premise that the latency newly added by inserting LLMCon is small enough not to be perceived, we measured this latency.
The added latency was about 1.5 milliseconds under normal load and about 5 milliseconds under high load.
The latency of connections across controllers was a median of 1.0 milliseconds over 20 trials for two instances on the same computer, and a median of 19.2 milliseconds over 19 trials when two instances at separate sites in Kodaira and Kokubunji, Tokyo, were connected through a virtual private network (Tailscale) without going through a relay server.

Compared with one frame, which is about 16.7 milliseconds, the latency added by inserting LLMCon is about one tenth of a frame, and the latency of connections across controllers slightly exceeds one frame; this is sufficient for actions applied in response to triggers but insufficient for frame-level synchronization.
Note that these values depend on the load, the computers, and the locations where they were measured.

\section{Application Cases}
\label{sec:cases}

In this section, for each of the five applications listed in Sect.~\ref{sec:intro}, we show through six cases that changes to how games are played that have different purposes can all be composed at the controller layer with the same vocabulary of rules that LLMCon provides.
In every case, a human gave the way of playing, and the LLM was responsible for selecting the game, preparing the execution environment, and writing down the rules.
Because use in research and publication in a paper were required, the games adopted this time are three reimplementations of well-known games whose rights are clearly defined (Space Invaders~\cite{SpaceInvaders-JS}, Tetris~\cite{Tetris-JS}, and Asteroids~\cite{AsteroidsReloaded}), and we made no changes to the code of any of them.
The screens of three of the six cases are shown in Fig.~\ref{fig:cases}.
For how each case actually runs, see the supplementary video\footnote{\url{https://github.com/qurihara/LLMCon/tree/main/video}}.
Claude Opus 5 was used as the LLM for generating the cases in this section.

\begin{figure}[tb]
\centering
\includegraphics[width=\textwidth]{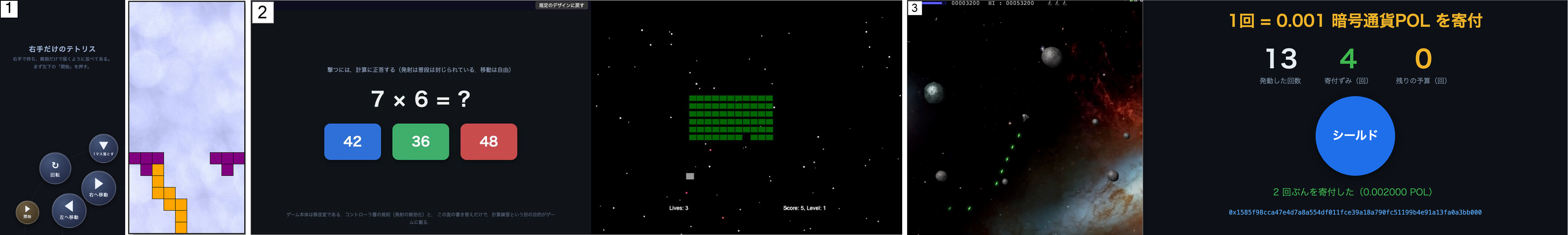}
\caption{Three of the cases in this section whose differences are conveyed by photographs of the screen. (1) is a right-handed controller designed by the LLM and Tetris played with it. (2) is a gamification case in Space Invaders in which the player must answer an arithmetic drill correctly to fire a shot. (3) is a gamification case in Asteroids in which using a powerful move becomes a donation. The on-screen text is in Japanese: (1) ``Tetris with the right hand only''; (2) ``To shoot, answer the calculation correctly''; (3) ``1 use = donate 0.001 of the cryptocurrency POL.''}
\label{fig:cases}
\end{figure}

\subsection{Difficulty Adjustment for Single-Player Games}
\label{sec:case-difficulty}

The case in this subsection is one in which players impose difficulty and constraints on themselves, and it corresponds to an implementation of the \emph{shibari} play described in Sect.~\ref{sec:intro}.
What differs from conventional practice is that the constraint does not depend on self-reporting and holds at the controller layer.
It is the player who imposes the constraint, but the judgment of which rule to apply and when can also be made by the LLM if the player entrusts it.

When one of the authors requested ``Show a case that adjusts the difficulty while watching how the game progresses,'' Space Invaders~\cite{SpaceInvaders-JS} was adopted.
The LLM combined \texttt{get\_state}, which obtains state, and observation of the screen with \texttt{set\_mapping} and composed a loop that lowers the sensitivity if the score is rising too fast and restores it if the score is rising too slowly.

\subsection{Skill-Gap Adjustment for Player-Versus-Player Games}
\label{sec:case-skill}

In this subsection, the party that imposes the constraint is not the player but a third party in a position to make the match work.
When one of the authors requested ``Show a case that gives an advanced player a slight handicap,'' the target adopted was Tetris~\cite{Tetris-JS}.
The LLM gave \texttt{set\_mapping} a response-delay rule and generated a configuration that delays the input by a specified number of milliseconds.
In falling-block puzzles, reaction time is directly linked to performance, so response delay functions as a handicap as it is, and because the delay is applied uniformly to all input, it is hard to notice.
An LLM in the position of referee reads the play situation of both players from snapshot images and rewrites the amount of response delay of the player on the dominant side.
Specifically, adjustment in both directions was achieved: it imposed 120 milliseconds on the dominant side and, on reading that this was too effective, relaxed it to 60 milliseconds.

\subsection{Connection of Different Games}
\label{sec:case-connect}

When one of the authors requested ``Show a case that connects two games,'' Asteroids and Tetris were adopted.
Using \texttt{add\_connection}, which connects across controllers, the LLM generated a rule that disables a button in one game with the completion of a ``command'' in the other game as the trigger.
When the input sequence ``down, right, fire'' is completed within the prescribed interval on the Asteroids side of player~1, the rotation button in the Tetris of player~2 is disabled for one second, which temporarily puts that player at a disadvantage, and it returns to normal after one second.
The sequence ``down, right, fire'' is a command that the LLM conceived and defined.

\subsection{Improved Accessibility}
\label{sec:case-access}

When one of the authors requested ``Show a case that makes a game playable with the right hand only,'' Tetris was adopted.
Without referring to the source code of the game, the LLM identified the start operation from what was displayed on the game's initial screen and the four inputs of left, right, rotate, and drop from general knowledge of Tetris, and gave \texttt{set\_controller\_ui}, which designs the form of the controller, a dedicated interface as HTML that has only the five inputs including start.
The LLM placed the inputs of this controller inside the arc that can be reached, centered on the base of the thumb of the right hand resting at the lower right, with more frequently used inputs placed closer and larger.

\subsection{Gamification}
\label{sec:case-gamification}

The practice of achieving non-game purposes within the redundant spaces of existing games has been organized as Toolification of Games~\cite{Toolification-JP}.
When one of the authors requested ``Show a case of Toolification of Games,'' Space Invaders was adopted.
The LLM combined the disabling of firing by \texttt{set\_mapping}, the rewriting of the interface by \texttt{set\_controller\_ui}, and the reading of answers by \texttt{get\_state}, and generated a way of playing in which ``the player must solve an arithmetic problem correctly to fire a shot.''
The LLM poses a problem; when the player presses one of the choices displayed on the interface of the virtual controller, the LLM grades it, and only when the answer is correct does firing become possible for just a few seconds.

The original paper on Toolification of Games gives as a case Coins for Two, in which donations are collected simply by playing Super Mario Bros.
When one of the authors requested ``Show a case of Toolification of Games that deals with donations, like Coins for Two,'' Asteroids was adopted.
The LLM combined a connection addressed to oneself by \texttt{add\_connection}, disabling by \texttt{set\_mapping}, and \texttt{get\_events}, which refers to the log, and generated a way of playing in which a donation in cryptocurrency is required to activate the shield that makes the player's ship invincible.

\subsection{Application to a Commercial Game}
\label{sec:case-commercial}

Separately from the six cases above, we also applied LLMCon to a commercial fighting game whose source code cannot be obtained (Street Fighter~6).
When one of the authors requested ``Please set it so that particular buttons are not used for the first 30 seconds,'' the LLM itself selected which buttons to prohibit, combined disabling with a time window, and generated a rule that imposes a constraint on the player by disabling, for 30 seconds only, the two buttons corresponding to medium punch and medium kick.
This rule worked in the actual game running on a real machine.
In addition, we have released to the fan community a customized version of LLMCon specialized for fighting games, which makes it possible to invert the input of particular buttons for the sake of competitiveness and to assign voice input through a microphone (Sect.~\ref{sec:arch}) to button input for the sake of accessibility.

\section{Discussion}
\label{sec:discussion}

\subsection{What Cannot Be Handled at the Controller Layer}
\label{sec:limits}

As the price of choosing the controller layer as the point of intervention, the information that can be used is limited to input signals.
Events that originate in the internal state of the game, such as a decrease in health or the defeat of an enemy, cannot be detected by the fast execution unit, and can be dealt with only at a reaction speed of several seconds to several tens of seconds by an LLM observing the screen.
Because connections across separate computers slightly exceed one frame, frame-level synchronization is also out of scope.

Under this constraint, what the LLM needs in order to interpret a game is the knowledge of ``which inputs the game uses.''
Because the rules that change how a game is played are described in the vocabulary of input, this knowledge can be obtained from any of published source code, manuals, the player's own report, and the log of input during play, and publication of the source code is not essential.
The referee of Sect.~\ref{sec:case-difficulty} operates on observation of the screen alone, the right-handed interface of Sect.~\ref{sec:case-access} was composed without referring to the source code, and in Sect.~\ref{sec:case-commercial} the same mechanism worked even for a commercial game whose source code cannot be obtained.

\subsection{Effects of Limiting Intervention to the Controller Layer and Controlling It with an LLM}
\label{sec:effects}

This research adopts two things at the same time: limiting intervention to the controller layer, and entrusting the decision of rules to an LLM.
The effect of limiting intervention to the controller layer is that, even for games whose source code cannot be obtained, the way of playing can be changed by a common method standardized on each platform.
This is something the authors also explored in GameControllerizer~\cite{GameControllerizer}.
Because the rules that change how a game is played are described using only the vocabulary of input, the game itself can be targeted while remaining a black box, and the approach can be applied as it is to commercial games whose source code cannot be obtained and to past game assets.
For famous titles, it can be expected that more suitable proposals and implementations can be made from the wide range of knowledge that exists on the Internet (Sect.~\ref{sec:limits}).

The effect of controlling with an LLM is that how to intervene can be designed from natural-language requests and dialogue with the user, changed in the middle of play, and that judgments made by observing the screen (such as the example of the referee in Sect.~\ref{sec:case-difficulty}) can be incorporated.
With tools that intervene in the controller layer without using an LLM, a person must design the way of intervening in advance for each game and each purpose, and it cannot be changed by stating a request during play.
However, the cases in this paper were generated from short request sentences alone, and we have not shown the realization of fine-grained control or well-tuned game balance.

Adopting both at the same time has three effects.
First, the LLM's judgments, which take several seconds, can be incorporated in the middle of play without causing any delay in the player's operations.
Even while the LLM is deciding rules, each individual input is processed by the fast execution unit in about 1.5 milliseconds, and the rules that have been decided are applied immediately to subsequent input (Sect.~\ref{sec:separation}).
This responsiveness cannot be obtained in a configuration in which the LLM makes judgments at runtime.
Second, the handicaps, \emph{shibari} play, and one-handed controllers listed in Sect.~\ref{sec:intro} are changes to how games are played that players already make, and LLMCon can realize them merely by a request in words, in the middle of play, and in a form that does not depend on self-reporting and cannot be violated.
Third, changes to how a game is played can be described as transferable knowledge while maintaining the brand value and the familiarity~\cite{Toolification-JP} of existing games.
Using an LLM, a clone of a game can easily be generated, but we consider that the satisfaction derived from brand value differs between an original game and a game generated to resemble it.
LLMCon treats changes to the properties of an original game as transferable knowledge described in natural language, such as ``what makes it harder'' and ``what is needed to play with one hand.''
This knowledge is accumulated in the form of the LLM skill that we have released, and can develop as collective intelligence.

\subsection{Consent of the Parties Concerned and Disclosure of Intervention}
\label{sec:consent}

In player-versus-player games, modifying the opponent's controller input must be done with care.
With hard-to-perceive skill-gap adjustment, a disadvantage can arise without the opponent perceiving it.
What distinguishes legitimate use from abuse is whether the parties concerned have consented to the modification of input being carried out.
If an organizer introduces it and the participants take part with that understanding, it can be a design that improves fairness, but use in which one unilaterally modifies the opponent's input to one's own advantage without notifying the opponent is not a use that this research envisions.
With LLMCon, one can compose not only operation that makes the intervention hard to perceive, as in Sects.~\ref{sec:case-difficulty} and~\ref{sec:case-skill}, but also operation that discloses the intervention, for example by visualizing or sonifying the rules currently applied.
Which to choose may be decided according to the situation, and in either case the consent of the parties concerned is a prerequisite.

\section{Conclusion}
\label{sec:conclusion}

In this paper, from the viewpoint that how a game is played is determined not only by the game itself but also at the controller layer, we proposed external game augmentation at the controller layer.
We carved out what the controller layer can do as a vocabulary of ``rules that change how a game is played,'' made it possible to compose them in combination from the outside, and implemented this vocabulary as the standalone tool LLMCon.
The latency newly added by LLMCon was about 1.5 milliseconds.
Furthermore, we showed that six cases differing in both purpose and target can be composed on the same principle.
LLMCon itself and the LLM skill are released as open source.
Future work includes connection with mechanisms that rapidly recognize the state of a game from the screen and sound, evaluation with participants, and verification of application to a wider variety of game titles and of the tuning of game balance.\label{bodyend}

\begin{credits}
\subsubsection{\ackname}
Part of this research was supported by JSPS KAKENHI Grant Numbers JP26KJ1991 and JP24K15248.
We express our sincere gratitude.
This English version was translated from the original Japanese paper with the assistance of a generative AI tool (Claude, Anthropic); the authors take full responsibility for its content.
\end{credits}

\bibliographystyle{splncs04}
\bibliography{llmcon_en}

\begin{thebibliography}{10}
\providecommand{\url}[1]{\texttt{#1}}
\providecommand{\urlprefix}{URL }
\providecommand{\doi}[1]{https://doi.org/#1}

\bibitem{GamePals}
Ahmetovic, D., Manzoni, M., Corti, F., Mascetti, S.: Video game accessibility
  through shared control for people with upper-limb impairments.
  arXiv:2601.11218 (2026)

\bibitem{MCP}
{Anthropic}: Model context protocol. \url{https://modelcontextprotocol.io/},
  accessed June 2026

\bibitem{MikamiDDA}
Araki, K., Kanematsu, Y., Matsuyoshi, S., Mikami, K.: A dynamic difficulty
  adjustment method that is hard for players to notice in high-difficulty
  games. In: Proceedings of the Entertainment Computing Symposium 2023. pp.
  293--297 (2023), (in Japanese)

\bibitem{Bateman}
Bateman, S., Mandryk, R.L., Stach, T., Gutwin, C.: Target assistance for subtly
  balancing competitive play. In: Proceedings of the SIGCHI Conference on Human
  Factors in Computing Systems (CHI 2011). pp. 2355--2364. ACM (2011).
  \doi{10.1145/1978942.1979287}

\bibitem{vgamepad}
Bouteiller, Y.: vgamepad. \url{https://github.com/yannbouteiller/vgamepad},
  accessed June 2026

\bibitem{NakamuraColor2}
Fujiwara, Y., Nakamura, S.: Verification using {Among Us} of controlling
  advantage and disadvantage in games considering color vision characteristics.
  In: Proceedings of the Entertainment Computing Symposium 2022. pp. 120--128
  (2022), (in Japanese)

\bibitem{NakamuraColor}
Fujiwara, Y., Ninomiya, K., Sasaki, M., Nakamura, S.: A basic study of colors
  through experiments using a deuteranope-simulation filter toward controlling
  advantage and disadvantage in games by color vision characteristics. Tech.
  Rep. 2021-HCI-191(6), IPSJ SIG Technical Report (2021), (in Japanese)

\bibitem{Gerling}
Gerling, K.M., Miller, M., Mandryk, R.L., Birk, M.V., Smeddinck, J.D.: Effects
  of balancing for physical abilities on player performance, experience and
  self-esteem in exergames. In: Proceedings of the SIGCHI Conference on Human
  Factors in Computing Systems (CHI 2014). pp. 2201--2210. ACM (2014).
  \doi{10.1145/2556288.2556963}

\bibitem{Tetris-JS}
Gordon, J.: javascript-tetris.
  \url{https://github.com/jakesgordon/javascript-tetris}, accessed August 2026

\bibitem{JoypadMCP}
{Joypad OS}: joypad-mcp: {MCP} server for driving a controller adapter as a
  synthetic player.
  \url{https://github.com/joypad-ai/joypad-os/tree/main/tools/joypad-mcp},
  accessed August 2026

\bibitem{SpaceInvaders-JS}
Kerr, D.: Space invaders. \url{https://github.com/dwmkerr/spaceinvaders},
  accessed August 2026

\bibitem{Toolification-JP}
Kurihara, K.: Toolification of games: A peripheral concept of gamification that
  achieves non-game purposes in the redundant spaces of existing games. IPSJ
  Journal  \textbf{58}(4),  919--931 (2017), (in Japanese)

\bibitem{GameControllerizer}
Kurihara, K., Doi, N.: {GameControllerizer}: Middleware for programming input
  to existing digital game. IPSJ Journal  \textbf{61}(11),  1680--1696 (2020),
  (in Japanese)

\bibitem{Picognizer}
Kurihara, K., Uemura, A., Itaya, A., Kitahara, T., Nagao, K.: Picognizer:
  Development and evaluation on a {JavaScript} library for detecting and
  recognizing synthesized sounds. IPSJ Journal  \textbf{60}(2),  397--410
  (2019), (in Japanese)

\bibitem{Game2X}
Kusakabe, K., Abe, Y., Sakamoto, D., Ono, T.: {Game-2-X}: A proposal of a
  system that connects different kinds of gameplay. In: Demonstrations and
  Posters of the Workshop on Interactive Systems and Software (WISS 2023)
  (2023), 1-A03 (in Japanese)

\bibitem{Symbiosis}
Maruyama, A., Hirahara, S., Kurihara, K.: Symbiosis with games: A study of
  methods for coexisting with daily activities by modifying the time axis of
  games. In: Proceedings of the Entertainment Computing Symposium 2026. pp.
  627--630 (2026), (in Japanese)

\bibitem{MaruyamaICEC}
Maruyama, A., Kurihara, K.: Mutually imperceptible skill adjustment in {VR} for
  making {Hyakunin Isshu Karuta} inclusive. In: Entertainment Computing -- ICEC
  2023. pp. 217--230. LNCS, Springer (2023). \doi{10.1007/978-981-99-8248-6_18}

\bibitem{Karuta}
Maruyama, A., Kurihara, K.: Discussion on the connection of different games
  sharing goal awareness and physical actions. In: 2024 IEEE 13th Global
  Conference on Consumer Electronics (GCCE). pp. 84--86 (2024).
  \doi{10.1109/GCCE62371.2024.10760802}

\bibitem{ViGEm}
{Nefarius Software Solutions}: {ViGEmBus}.
  \url{https://github.com/nefarius/ViGEmBus}, accessed June 2026

\bibitem{Orak}
Park, D., et~al.: Orak: A foundational benchmark for training and evaluating
  {LLM} agents on diverse video games. arXiv:2506.03610 (2025)

\bibitem{controller_mcp}
Perry, B.: controller\_mcp: {Xbox} controller {MCP} server.
  \url{https://glama.ai/mcp/servers/@bcperry/controller_mcp}, accessed June
  2026

\bibitem{AsteroidsReloaded}
Roast, K.: Asteroids [reloaded].
  \url{https://github.com/kevinroast/Asteroids-Reloaded}, accessed August 2026

\bibitem{SUKI}
Shang, Y., Bahrami, S., Diefenbach, P.: {SUKI+}: System for unified kinematic
  input, general purpose kinematic input convertor. In: Companion Proceedings
  of the ACM SIGGRAPH Symposium on Interactive 3D Graphics and Games (I3D). ACM
  (2025). \doi{10.1145/3722564.3728388}

\bibitem{EnableController}
Shang, Y., Diefenbach, P.: {EnableController}: Generative kinematics for
  universal access and gamified rehabilitation. In: ACM SIGGRAPH 2026 Emerging
  Technologies. ACM (2026). \doi{10.1145/3799826.3812430}

\bibitem{VicencioMoreira}
Vicencio-Moreira, R., Mandryk, R.L., Gutwin, C.: Now you can compete with
  anyone: Balancing players of different skill levels in a first-person shooter
  game. In: Proceedings of the 33rd Annual ACM Conference on Human Factors in
  Computing Systems (CHI 2015). pp. 2255--2264. ACM (2015).
  \doi{10.1145/2702123.2702242}

\bibitem{PartyAssist}
Wen, C.Y., Hong, S.S.K., Liao, J.J., Lai, R.C., Lai, Z.Y., Liu, S.C., Tang,
  H.H., Chen, M.Y.: Keeping everyone in the game: Bringing ability-inclusive
  family co-play to unmodified console games. In: Proceedings of the 2026 CHI
  Conference on Human Factors in Computing Systems (CHI 2026). ACM (2026).
  \doi{10.1145/3772318.3791958}

\bibitem{LLMTester}
Xiao, C., Yang, B.Z.: {LLMs} may not be human-level players, but they can be
  testers: Measuring game difficulty with {LLM} agents. Proceedings of the ACM
  on Human-Computer Interaction  \textbf{9}(CHI PLAY) (2025).
  \doi{10.1145/3748634}

\bibitem{YuiFukuchi}
Yui, T., Fukuchi, K.: A study of hard-to-notice operation assistance for a
  narrow-path passing task with stick input. In: Proceedings of the
  Entertainment Computing Symposium 2025. pp. 226--233 (2025), (in Japanese)

\end{thebibliography}

\end{document}